\documentclass[prl,reprint,aps,superscriptaddress,longbibliography]{revtex4-2}

\usepackage[pdftex]{graphicx}

\usepackage{dcolumn}
\usepackage{bm}
\usepackage{amsmath}
\usepackage{amssymb}
\usepackage[normalem]{ulem}
\usepackage{braket}
\usepackage{bbold}

\usepackage[caption=false]{subfig}
\graphicspath{ {figsA/} }

\usepackage{hyperref}
\usepackage[usenames,dvipsnames]{xcolor}
\hypersetup{colorlinks=true,
linkcolor=ForestGreen,
citecolor=RoyalBlue,
filecolor=BrickRed,
urlcolor=RoyalBlue,
filebordercolor={.8 .8 1},
urlbordercolor={.8 .8 0}
}%

\usepackage{tikz}
\usetikzlibrary{positioning}

\newcommand{\e}{\varepsilon}

\renewcommand{\[}{\left[}

\renewcommand{\b}[1]{\mathbf{#1}} 

\newcommand{\bs}[1]{\boldsymbol{#1}}
\renewcommand{\d}{\partial}

\renewcommand{\Re}{\operatorname{\text{Re}}}
\renewcommand{\Im}{\operatorname{\text{Im}}}

\newcommand{\Z}{\mathbb{Z}}
\newcommand{\I}{\mathbb{1}}
\newcommand{\T}{\mathcal{T}}

\newcommand{\C}{\mathcal{C}}

\newcommand{\subheader}[1]{\vspace{4pt}\noindent{\bf #1 -- }}

\DeclareMathOperator{\Tr}{tr}
\begin{document}

\title{Pinning Topological Entanglement Entropy on the Torus by Lattice Symmetries}

\author{Nai Chao Hu}
\affiliation{Max Planck Institute for Solid State Research, D-70569 Stuttgart, Germany}
\affiliation{Department of Condensed Matter Physics, Weizmann Institute of Science, Rehovot 76100, Israel}

\begin{abstract}
Entanglement diagnostics, and in particular the topological entanglement entropy across cylindrical bipartitions on a torus, provide a universal fingerprint of topological order, yet they are rarely extracted outside tensor-network methods because numerical ground states mix degenerate topological sectors in an unknown way. Here we show that point-group symmetries can remove this ambiguity exactly: projecting a single wave function onto a suitable symmetry sector fixes the mixing correction, so the effective topological entanglement entropy takes a universal value set by anyon statistics for some or all R\'enyi indices; for $C_3$-symmetric Abelian phases, the existence of such a sector depends only on the ground state degeneracy. Comparing symmetry-equivalent cuts on one torus yields the mixing correction accurately at a single system size, and provides additional information to distinguish phases with identical total quantum dimension. Exact diagonalization benchmarks on perturbed $\Z_2$ toric-code and doubled-semion models confirm our methods' robustness to finite-size effects, turning symmetry projection into an efficient probe of topological order.
\end{abstract}

\maketitle

\paragraph*{Introduction ---}
Topologically ordered phases stand outside the Landau paradigm of local symmetry breaking~\cite{Wen1990,Wen2017}. They are characterized by long-range entanglement, emergent anyons with fractional statistics, and topology-dependent ground-state degeneracy~\cite{Wen1990Niu,Oshikawa2006}, making them central to both the theoretical understanding of phases of matter~\cite{Savary2017} and fault-tolerant quantum technology~\cite{Kitaev2003,Nayak2008}. Numerically, neural quantum states (NQS)~\cite{Carleo2017,Lange2024} within variational Monte Carlo (VMC) have emerged as a capable tool for frustrated two-dimensional magnets, achieving high accuracy on periodic tori competitive with tensor-network methods~\cite{Nomura2021,Roth2023,Chen2024}. Yet diagnosing topological order reliably in an optimized torus wave function remains an open challenge.

Without a local order parameter, numerical identification relies on the topological entanglement entropy (TEE) $\gamma=\ln D$, where $D$ is the total quantum dimension~\cite{Kitaev2006,Levin2006,Flammia2009,Isakov2011,Zhang2011TEE}. The seminal work of Kitaev--Preskill and Levin--Wen using contractible patch subtractions~\cite{Kitaev2006,Levin2006} requires every patch and boundary separation to exceed the correlation length $\xi$, incurring large finite-size errors when $\xi$ is an appreciable fraction of the linear size $L$. Bipartitions with noncontractible boundaries, on the other hand, avoid corners and maximize boundary separation~\cite{Furukawa2007,Jiang2012}. The commonly used cylinder density-matrix renormalization group (DMRG) naturally selects minimally entangled states (MESs) of definite anyon flux and can extract TEE directly~\cite{Jiang2012}; even then, TEE alone cannot separate distinct phases with the same $D$, such as the $\Z_2$ toric code~\cite{Kitaev2003} and doubled-semion order~\cite{Levin2005}.

Unbiased torus methods such as NQS, VMC, and exact diagonalization (ED) face a further obstacle: without low-entanglement bias, an optimized ground state converges to an unknown coherent superposition of the $r$ degenerate topological sectors~\cite{Dong2008,Zhang2012}, as observed empirically in NQS~\cite{HibatAllah2023}. Mixing adds a nonnegative classical entropy $S_n^{\text{cl}}$ to the R\'enyi-$n$ cylinder entropy, shifting the intercept from $-2\gamma$ to $-2\gamma_{\text{eff}}=-2\gamma+S_n^{\text{cl}}$ according to the unknown sector weights (defined in Eq.~\eqref{eq:mt_mes_Sn}). Reconstructing individual MESs and full modular matrices resolves both sector mixing and the ambiguity in $\gamma$~\cite{Zhang2012,Cincio2013,Moradi2015,Li2022}, but requires all $r$ degenerate ground states, which is rarely practical in VMC or NQS.

In this Letter, we make precise that the empirically observed MES mixing is unavoidable in any $C_3$- or $C_4$-rotation-symmetric ground state of any (bosonic) topological order: no rotation eigenstate is a single MES. Yet the same rotational symmetry also constrains how those sectors mix. We prove that in any one-dimensional symmetry sector, the sector amplitudes are fixed up to a global phase solely by anyon statistics and chiral central charge, pinning $-2\gamma_{\text{eff}}$ for every R\'enyi index ($n\geq1$) and protecting a unique ground state inside that sector by an $O(1)$ bulk gap. In particular, an exact $C_3$ trace condition guarantees the existence of such a sector for every Abelian order of rank $2\leq r\leq6$, and excludes one for $r=7$, $8$, and $r\geq10$. Since lattice point-group symmetry projection is already standard in VMC~\cite{Tahara2008}, NQS~\cite{Choo2018,Choo2019,Nomura2021Symm,Nomura2021,Roth2023,Chen2024}, and ED~\cite{Sandvik2010,Wietek2018}, this resolves the TEE ambiguity within a single wave function. Finally, we showcase two additional pinning mechanisms beyond one-dimensional irreducible representations (irreps) from a single symmetry: (i) with additional mirror symmetry, effective TEE from nontrivial $C_3$ sectors can be extracted between equivalent cuts, enabling a single-system-size calculation via canceling the non-universal area-law term; and (ii) even in a multidimensional $A_1$ sector, symmetry constraints and algebraic identities can still pin particular R\'enyi-$n$ intercepts.

We demonstrate all three pinning mechanisms by ED of perturbed $\Z_2$ toric-code and doubled-semion models on honeycomb tori of up to $75$ spins. Single-size subtraction achieves much smaller finite-size errors than even the largest contractible Kitaev--Preskill patch across the entire deconfined phase, while both single-size and one-dimensional rotation pinning remain more accurate closer to confinement and distinguish toric-code and doubled-semion order even though their TEEs coincide.

\begin{figure}[t]
\centering
\includegraphics[width=\columnwidth]{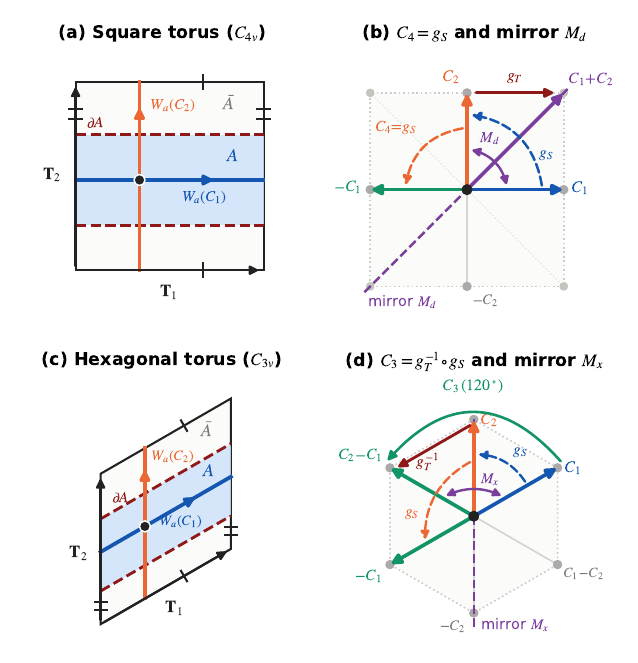}
\caption{Cylindrical bipartitions and symmetry actions on square ($C_{4v}$, top) and hexagonal ($C_{3v}$, bottom) tori. (a, c)~Fundamental domains spanned by periodic vectors $\b T_1,\b T_2$ (matching ticks identified), showing strip $A$ (blue), boundaries $\d A$ (dashed), and intersecting loops $W_a(C_1),W_a(C_2)$. (b, d)~Action of $C_4=g_S$ and mirror $M_d$ on $C_{4v}$ cycles, and of $C_3=g_T^{-1}\circ g_S$ and mirror $M_x$ on $C_{3v}$ cycles.}
\label{fig:torus_cycles}
\end{figure}

\paragraph*{Setup and notation ---}
Consider a gapped two-dimensional bosonic topological order with correlation length $\xi$ and $r$ torus ground states, one per anyon species $a$ ($a=1$ being the vacuum). Cutting the torus of linear size $L$ along two parallel minimal loops along cycle $C_1$ defines a cornerless cylindrical strip $A$ of width $\ell\leq L/2$ (Figs.~\ref{fig:torus_cycles}(a) and~\ref{fig:torus_cycles}(c))~\cite{Furukawa2007,Jiang2012}. The Wilson-loop operators $W_b(C_1)$ transporting anyon $b$ around $C_1$ lie inside $A$ and mutually commute on the ground-state manifold, defining an orthonormal flux-eigenstate basis $\{\ket{\Xi_a^{(1)}}\}$. Because $W_b(C_1)$ acts solely inside $A$ and distinguishes $a\neq b$, the reduced density matrices $\rho_{A,a}=\Tr_{\bar A}(\ket{\Xi_a^{(1)}}\bra{\Xi_a^{(1)}})$ have orthogonal supports up to $O(e^{-L/\xi})$~\cite{Dong2008,Zhang2012}. Any normalized ground state $\ket\psi=\sum_a c_a\ket{\Xi_a^{(1)}}$ therefore has a block-diagonal reduced density matrix $\rho_A=\sum_a|c_a|^2\rho_{A,a}$. Direct evaluation of the R\'enyi-$n$ entropy $S_n(A)=\frac{1}{1-n}\ln\Tr(\rho_A^n)$ for Abelian anyons yields~\cite{Zhang2012}
\begin{equation}
S_n(A)=2\alpha_n L-2\gamma+\frac{1}{1-n}\ln\!\left(\sum_a |c_a|^{2n}\right),
\label{eq:mt_mes_Sn}
\end{equation}
where the first term is dictated by the area law, with $\alpha_n$ the non-universal coefficient; the second term is the TEE; and the last term, which we denote by $S_n^{\text{cl}}\geq0$ henceforth~\footnote{In a non-Abelian phase, quantum dimensions $d_a>1$ modify the mixing term to $S_n^{\text{cl}}=\frac{1}{1-n}\ln\big(\sum_a |c_a|^{2n} d_a^{2(1-n)}\big)$.}, is the classical entropy from state superposition. Each flux eigenstate $\ket{\Xi_a^{(1)}}$ has $S_n^{\text{cl}}=0$, minimizes $S_n(A)$ across the cut, and is hence a \emph{minimally entangled state}~\cite{Zhang2012}; any superposition adds $S_n^{\text{cl}}>0$ and reduces $2\gamma_{\text{eff}}=2\gamma-S_n^{\text{cl}}$.

To understand symmetry effects on the MES basis, we consider orientation-preserving transformations of the torus cycles $(C_1,C_2)$, which are generated by the cycle exchange $g_S:(C_1,C_2)\mapsto(C_2,-C_1)$ and the Dehn twist $g_T:(C_1,C_2)\mapsto(C_1,C_2+C_1)$ (Figs.~\ref{fig:torus_cycles}(b) and~\ref{fig:torus_cycles}(d))~\cite{Verlinde1988,Wen1990,Zhang2012,Li2022}. In the $C_1$-cut MES basis $\{\ket{\Xi_a^{(1)}}\}$, these act as unitary modular matrices $U_S$ and $U_T$: each modular transformation $g$ acts via a unitary matrix $U_g$ satisfying $U_g W_a(C) U_g^\dagger=W_a(g(C))$~\cite{Zhang2012}, but they can also be read off directly from anyon statistics~\cite{Kitaev2006Anyons}. Because $g_T$ fixes $C_1$, $U_T$ is diagonal and encodes each anyon's self-exchange phase (topological spin) $\theta_a$ up to an overall phase $e^{-i\pi c_-/12}$ set by the chiral central charge $c_-$. Because $g_S$ maps $C_1$ to $C_2$, $U_S$ rotates to the $C_2$-cut basis, $\ket{\Xi_a^{(2)}}=U_S\ket{\Xi_a^{(1)}}$; its entries $(U_S)_{ab}$ encode mutual anyon braiding, with a positive vacuum row $(U_S)_{1a}=d_a/D$ in any bosonic topological order~\cite{Kitaev2006Anyons}. For any Abelian phase ($d_a=1$, fusion group $\mathcal{A}$ of order $r$), the mutual braiding phase $\mathcal{B}(a,b)\equiv\theta_{a\times b}/(\theta_a\theta_b)$ fixes both matrices from the self-exchange phases~\cite{Kitaev2006Anyons},
\begin{equation}
(U_S)_{ab}=\frac{1}{\sqrt r}\,\mathcal{B}(a,\bar b),\ 
(U_T)_{ab}=e^{-i\pi c_-/12}\,\theta_a\,\delta_{ab},
\label{eq:mt_ab_ST}
\end{equation}
where $\bar b$ is the antiparticle of $b$ ($\theta_{\bar b}=\theta_b$).

When translations act trivially on the ground-state manifold and point-group symmetries neither permute nor fractionalize anyons, their action follows geometrically from Figs.~\ref{fig:torus_cycles}(b) and~\ref{fig:torus_cycles}(d). On a square torus ($C_{4v}$), $90^\circ$ rotation coincides with cycle exchange ($U_{C_4}=U_S$), while diagonal reflection $M_d$ fixes $C_1+C_2$ and acts as a Dehn twist with orientation reversal in the diagonal basis $\ket{\Xi_a^{(C_1+C_2)}}=U_T U_S\ket{\Xi_a^{(1)}}$. On a hexagonal or triangular torus ($C_{3v}$), $120^\circ$ rotation factors as $C_3=g_T^{-1}\circ g_S$, giving $U_{C_3}=U_T^{-1}U_S$ (with $U_{C_3}^3=\I$ even when anyons differ from their antiparticles~\cite{SM}).

\paragraph*{Inescapable MES mixing ---}
We first show that no single MES can be invariant under $C_3$ or $C_4$ in any two-dimensional bosonic topological order, extending the observation in Ref.~\cite{Zhang2012} that lattice rotations mix MESs. Suppose that $U_{C_3}\ket{\Xi_b^{(1)}}=\lambda\ket{\Xi_b^{(1)}}$ with $|\lambda|=1$. Multiplying on the left by diagonal $U_T$ yields $U_S\ket{\Xi_b^{(1)}}=\mu\ket{\Xi_b^{(1)}}$ with $\mu\equiv\lambda e^{-i\pi c_-/12}\theta_b$ ($|\mu|=1$); the $C_4$ assumption $U_S\ket{\Xi_b^{(1)}}=\mu\ket{\Xi_b^{(1)}}$ reaches the same equation directly. Projecting onto the vacuum MES $\bra{\Xi_1^{(1)}}$ and inserting the positive vacuum row $(U_S)_{1b}=d_b/D$ gives
\begin{equation}
\frac{d_b}{D}=\bra{\Xi_1^{(1)}}U_S\ket{\Xi_b^{(1)}}=\mu\,\delta_{1b}.
\label{eq:mt_noMES}
\end{equation}
The overlap condition Eq.~\eqref{eq:mt_noMES} fails for $b\neq1$ (since $d_b/D>0$) and for $b=1$ (since $d_a\geq1$ and topological degeneracy imply $D=\sqrt{\sum_a d_a^2}\geq\sqrt2$, giving $1/D<1=|\mu|$). The same contradiction holds even if rotation permutes anyons or introduces diagonal symmetry-fractionalization phases: any anyon permutation preserves quantum dimensions and fixes the vacuum, while diagonal phases only modify the unit-modulus factor $\mu$ in the overlap relation Eq.~\eqref{eq:mt_noMES}.

Two consequences follow immediately. First, every $C_3$- or $C_4$-symmetric ground state is a superposition of at least two MESs with $S_n^{\text{cl}}>0$ and $2\gamma_{\text{eff}}<2\gamma$: a rotation-symmetric variational state never exhibits the full $-2\gamma$ on a minimal cut. Second, because no basis state $\ket{\Xi_b^{(1)}}$ is an eigenstate, neither $U_{C_3}$ nor $U_{C_4}$ can be proportional to $\I$. Both rotations therefore split the $r$-dimensional ground-state manifold into at least two orthogonal eigenspaces, already guaranteeing a one-dimensional symmetry sector whenever $r=2$ or $r=3$.

\paragraph*{Pinning with one-dimensional sectors ---}
In VMC, NQS, and ED on periodic tori, projecting a variational state onto component $j$ of a point-group irrep $R$ of dimension $d_R$ applies the standard projector~\cite{Tahara2008,Sandvik2010,Choo2018}
\begin{equation}
P_{R,j}=\frac{d_R}{|G|}\sum_{g\in G}\big[D^{(R)}_{jj}(g)\big]^*\,U_g,
\label{eq:mt_proj}
\end{equation}
where $U_g$ represents $g$ in the point group $G$ and $D^{(R)}(g)$ is its unitary matrix representation. Inside the $r$-dimensional topological ground-state manifold, the projected subspace has dimension equal to the multiplicity of irrep $R$. Ideal pinning occurs when this multiplicity is one, leaving a one-dimensional subspace that completely fixes the amplitudes $\{c_a\}$ up to a global phase. This pins $S_n^{\text{cl}}$ and the scaling intercept $-2\gamma_{\text{eff}}$ in the cylinder-entropy relation Eq.~\eqref{eq:mt_mes_Sn} for \emph{every} R\'enyi index ($n\geq1$). We first consider using only the single symmetry $G=C_3$. Using an exact trace condition on $U_{C_3}$, we show that at least one such sector exists for every Abelian order with $2\leq r\leq6$, but never exists for any $r\geq7$, except for the special case $r=9$.

This condition is established by evaluating $|\Tr U_{C_3}|^2$ in two bases: in the $C_3$ eigenbasis via the rotation-irrep multiplicities, and in the MES basis via the modular action. On the one hand, because $U_{C_3}^3=\I$, $\Tr U_{C_3}=N_1+N_\omega\omega+N_{\bar\omega}\bar\omega$ with eigenvalues $1$, $\omega\equiv e^{2\pi i/3}$, and $\bar\omega$, and the corresponding multiplicities $N_1,N_\omega,N_{\bar\omega}$. Simple algebra gives $|\Tr U_{C_3}|^2 = \tfrac12[(N_1-N_\omega)^2+(N_\omega-N_{\bar\omega})^2+(N_{\bar\omega}-N_1)^2]$ as the imbalance among the three eigenspaces. On the other hand, using $U_{C_3}=U_T^{-1}U_S$ with the Abelian modular relation Eq.~\eqref{eq:mt_ab_ST} gives $\Tr U_{C_3}=e^{i\pi c_-/12}\sum_{a\in\mathcal{A}}\theta_a^{-3}/\sqrt r$. Squaring removes the chiral phase $e^{i\pi c_-/12}$, giving $|\Tr U_{C_3}|^2=\tfrac{1}{r}\sum_{a,b\in\mathcal{A}}\theta_a^{-3}\theta_b^3$. Changing variables to $y=a\times\bar b$ and applying multiplicativity of braiding $\mathcal{B}(a,b\times c)=\mathcal{B}(a,b)\,\mathcal{B}(a,c)$ yields
\begin{equation}
|\Tr U_{C_3}|^2=\frac{1}{r}\sum_{y\in\mathcal{A}}\theta_y^{-3}\sum_{b\in\mathcal{A}}\mathcal{B}(y^3,b)^*=\sum_{y\in\mathcal{A}[3]}\theta_y^{-3}=|\mathcal{A}[3]|,
\label{eq:mt_trC3_ab}
\end{equation}
where the second equality uses unitarity of $U_S$, $\sum_b\mathcal{B}(y^3,b)^*=r\,\delta_{y^3,1}$, to restrict the sum to $\mathcal{A}[3]\equiv\{y\in\mathcal{A}:y^3=1\}$, and the last equality uses $\theta_y^3=1$ for every $y\in\mathcal{A}[3]$~\cite{SM}. Equating the two right-hand sides directly constrains the $C_3$ eigenvalue multiplicities,
\begin{equation}
\frac12\big[(N_1-N_\omega)^2+(N_\omega-N_{\bar\omega})^2+(N_{\bar\omega}-N_1)^2\big]=|\mathcal{A}[3]|.
\label{eq:mt_trace_law}
\end{equation}
Because $\mathcal{A}[3]$ is a subgroup of $\mathcal{A}$ whose order is a power of $3$ dividing $r$, the multiplicity constraint Eq.~\eqref{eq:mt_trace_law} determines which ranks admit a one-dimensional $C_3$ sector. Whenever $3\nmid r$, $|\mathcal{A}[3]|=1$ forces the unordered multiplicities $\{N_1,N_\omega,N_{\bar\omega}\}$ to differ by at most $1$ without all being equal, yielding $\{1,1,0\}$, $\{2,1,1\}$, and $\{2,2,1\}$ for $r=2,4,5$ (each containing a $1$), versus $\{3,2,2\}$ and $\{3,3,2\}$ for $r=7,8$. At $r=3$ and $r=6$, $|\mathcal{A}[3]|=3$ uniquely forces $\{2,1,0\}$ and $\{3,2,1\}$, again guaranteeing a one-dimensional sector. For any $r\geq10$, setting one multiplicity to $1$ bounds the left side of the multiplicity constraint Eq.~\eqref{eq:mt_trace_law} below by $(r-3)^2/4>r\geq|\mathcal{A}[3]|$~\cite{SM}, excluding one-dimensional $C_3$ sectors altogether, while at $r=9$, $|\mathcal{A}[3]|=3$ forces $\{4,3,2\}$ and $|\mathcal{A}[3]|=9$ allows both $\{5,2,2\}$ and $\{4,4,1\}$. 

Assuming we have a $C_3$ eigenvalue $\lambda$ with multiplicity one, the projector Eq.~\eqref{eq:mt_proj} becomes $P_\lambda=\tfrac13(\I+\bar\lambda U_{C_3}+\lambda U_{C_3}^2)$. Its diagonal entries give the MES weights directly:
\begin{equation}
|c_a|^2=\frac{1}{3}\!\left[1+\frac{2}{\sqrt r}\,\Re\!\left(\bar\lambda\,e^{i\pi c_-/12}\,\theta_a^{-3}\right)\right],
\label{eq:mt_C3_weights}
\end{equation}
where we used the diagonal entries of $U_{C_3}$. Now it is transparent that the pinned $S_n^{\text{cl}}$ follows directly from the topological spins $\theta_a$ and chiral central charge $c_-$.

Beyond pinning every R\'enyi index, one-dimensional sectors bring two practical advantages for variational optimization. First, unlike a multi-dimensional symmetry sector containing exponentially split topological ground states separated by $O(e^{-L/\xi})$, a one-dimensional sector isolates a unique topological ground state protected by the $O(1)$ bulk excitation gap. Second, targeting a complex rotation sector $C_3=\omega$ requires neither mirror symmetry nor a complex neural network: because $U_{C_3}$ is a real permutation in the computational basis, any eigenstate $\psi$ with $U_{C_3}\psi=\omega\psi$ has its complex conjugate $\psi^*$ in the $\bar\omega$ sector, which is annihilated by the projector $P_\omega$. Hence $P_\omega(2\Re\psi)=\psi$ identically, so a purely real variational ansatz projected by $P_\omega$ spans the entire complex $C_3=\omega$ subspace.

We now illustrate our theory on the $\Z_2$ toric code~\cite{Kitaev2003} ($\mathcal{A}=\{1,e,m,\e\}$, $\theta_\e=-1$) and doubled-semion order~\cite{Levin2005} ($\mathcal{A}=\{1,s,\bar s,b\}$, $\theta_s=i$, $\theta_{\bar s}=-i$), both non-chiral ($c_-=0$) with total quantum dimension $D=2$ and $(N_1,N_\omega,N_{\bar\omega})=(2,1,1)$ by mirror symmetry. Inserting the spins into the weight formula Eq.~\eqref{eq:mt_C3_weights} directly gives the $C_3=\omega$ weights $(\tfrac16,\tfrac16,\tfrac16,\tfrac12)$ in the $\Z_2$ toric code versus $(\tfrac16,\tfrac{2+\sqrt3}{6},\tfrac{2-\sqrt3}{6},\tfrac16)$ in doubled-semion order (with $s\leftrightarrow\bar s$ exchanged for $\bar\omega$), giving R\'enyi-$2$ intercepts of $-\ln(4/3)$ and $-2\ln(4/3)$ on all minimal cuts and already separating the two phases by a factor of two~\cite{SM}.

\paragraph*{Mirror symmetry: single-size cancellation ---}
Adding mirror reflection $M_x$ upgrades $C_3$ to $C_{3v}$ and eliminates circumference extrapolation altogether. Geometrically, $M_x$ fixes $C_2$ while exchanging $C_1\leftrightarrow C_2-C_1$ (Fig.~\ref{fig:torus_cycles}(d)), so in the $C_2$-cut basis $\ket{\Xi_a^{(2)}}=U_S\ket{\Xi_a^{(1)}}$ it acts as an inverse Dehn twist combined with orientation reversal~\cite{SM}. Because $M_x$ pairs the unique $C_3=\omega$ and $\bar\omega$ states into one two-dimensional irrep $E$ (giving $2A_1\oplus E$ in both phases), projecting onto the mirror-odd component $(E,M_x=-1)$ via the real projector $P_{E,-}=\tfrac16(2\I-U_{C_3}-U_{C_3}^2)(\I-U_{M_x})$ from the projection formula Eq.~\eqref{eq:mt_proj} still isolates a one-dimensional subspace while breaking $C_3$ between cycles $C_1$ and $C_2$. For the $\Z_2$ toric code, reflection leaves all anyon species unchanged, so $M_x$ acts directly as $U_T^{-1}=\mathrm{diag}(1,1,1,-1)$ in the $C_2$-cut basis~\cite{SM}. Its unique $-1$ eigenstate is therefore the pure MES along $C_2$, $\ket{\psi_{E,-}}=\ket{\Xi_\e^{(2)}}$, which carries $S_n^{\text{cl}}=0$ along $C_2$, while along $C_1$ and $C_2-C_1$ $\ket{\psi_{E,-}}=U_S\ket{\Xi_\e^{(1)}}$ gives $S_n^{\text{cl}}=2\ln 2$. Because $C_3$ relates $C_1$ and $C_2$, both cuts share the same local boundary and area-law term $2\alpha_n L$, so subtracting them on the same real wave function cancels $2\alpha_n L$ at a single torus size for every $n\geq1$,
\begin{equation}
S_n(A_{C_1})-S_n(A_{C_2})=2\ln2+O(e^{-L/\xi}).
\label{eq:mt_Z2_diff}
\end{equation}
Its mirror-even partner $(E,M_x=+1)$ similarly gives a pinned cut difference $S_2(A_{C_2})-S_2(A_{C_1})=\ln(7/4)$~\cite{SM}.

In doubled-semion order, spatial reflection reverses chirality ($\theta_a\to\theta_a^*$) and exchanges $s\leftrightarrow\bar s$, so in the $C_2$-cut basis $M_x$ combines this exchange with $U_T^{-1}=\mathrm{diag}(1,-i,i,1)$~\cite{SM}. Its unique $-1$ eigenstate is the equal two-MES superposition $\ket{\psi_{E,-}}=\tfrac{1}{\sqrt2}(e^{-i\pi/4}\ket{\Xi_s^{(2)}}+e^{i\pi/4}\ket{\Xi_{\bar s}^{(2)}})$, carrying intercept $-\ln2$ along $C_2$ and $0$ along $C_1$. Subtracting the two cuts halves the toric-code signal Eq.~\eqref{eq:mt_Z2_diff} for every $n\geq1$,
\begin{equation}
S_n(A_{C_1})-S_n(A_{C_2})=\ln2+O(e^{-L/\xi}),
\label{eq:mt_DS_diff}
\end{equation}
again within one real wave function. Because $M_x$ acts through $U_T^{-1}$ along $C_2$, this single-size subtraction directly probes anyon self-exchange statistics.

\paragraph*{Time reversal: R\'enyi-$2$ locking in $A_1$ ---}
Most variational and ED simulations target the default $A_1$ sector, which has multiplicity two on a $C_3$-symmetric $\Z_2$ toric code. Although one-dimensional pinning no longer applies, combining $C_3$ with time-reversal symmetry still locks the VMC-accessible R\'enyi-$2$ intercept~\cite{Hastings2010} algebraically. Imposing $U_{C_3}\ket\psi=\ket\psi$ via the $\Z_2$ modular matrices~\cite{SM} forces $c_\e=0$ and $c_1=c_e+c_m$, for which unit norm implies $\sum_a|c_a|^4=\tfrac12-2[\Im(c_e c_m^*)]^2$. A time-reversal-symmetric state with real amplitudes then yields $S_2^{\text{cl}}=\ln2$ and locks the R\'enyi-$2$ intercept to $-\ln2$ independently of finite-size tunneling within $A_1$. 

\begin{table*}[t]
\centering
\begin{ruledtabular}
\begin{tabular}{llccccc}
Phase & Sector & Cut & Dim & $n$ & $-2\gamma_{\text{eff}}$ & $\Delta S_n$ \\
\colrule
$\Z_2$ toric code & $C_3$ complex $\omega,\bar\omega$ & minimal & 1 & all$^*$ & $-\ln(4/3)$ & $0$ \\
Doubled semion & $C_3$ complex $\omega,\bar\omega$ & minimal & 1 & all$^*$ & $-2\ln(4/3)$ & $0$ \\
$\Z_2$ toric code & $C_{4v}$ real $B_1$ & $C_1\!+\!C_2$ ($C_1$) & 1 & all & $-2\ln2$ ($0$) & -- \\
Doubled semion & $C_{4v}$ real $B_1$ & $C_1\!+\!C_2$ ($C_1$) & 1 & all & $-\ln2$ ($0$) & -- \\
DS / $e\!\leftrightarrow\!m$ $\Z_2$ & $C_{4v}$ real $B_2$ & $C_1,\,C_1\!+\!C_2$ & 1 & all & $-\ln2$ & -- \\
$e\!\leftrightarrow\!m$ $\Z_2$ SET & $C_{3v}$ real $A_2$ & minimal & 1 & all & $-\ln2$ & $0$ \\
$\mathrm{SU}(2)_1$ & $C_4$ ($\pm1$) / $C_3$ ($1,\omega$) & minimal & 1 & all$^*$ & $-\ln(3/2)$ / $-\ln(4/3)$ & $0$ \\
$\mathrm{SU}(3)_1$ & $C_4$ ($\pm1,i$) & minimal & 1 & all$^*$, all & $-\ln[(6\!\pm\!\sqrt3)/4],\,-\ln(3/2)$ & $0$ \\
\colrule
$\Z_2$ toric code & $C_{3v}$ real $(E,M_x\!=\!-1)$ & $C_2$ ($C_1$) & 1 & all & $-2\ln2$ ($0$) & $2\ln2$ \\
Doubled semion & $C_{3v}$ real $(E,M_x\!=\!-1)$ & $C_2$ ($C_1$) & 1 & all & $-\ln2$ ($0$) & $\ln2$ \\
$\Z_2$ toric code & $C_{3v}$ real $A_1$ & minimal & 2 & $2$ & $-\ln2$ & $0$ \\
\end{tabular}
\end{ruledtabular}
\caption{Selected symmetry-pinned Abelian cylinder diagnostics from the cylinder-entropy relation Eq.~\eqref{eq:mt_mes_Sn} (top: one-dimensional circumference scaling; bottom: single-size cancellation and real-$A_1$ R\'enyi-$2$ locking; derivations in Ref.~\cite{SM}). Here DS denotes doubled semion, ``minimal'' denotes all symmetry-equivalent minimal cycles, ``Dim'' is the projected ground-state subspace dimension, and $\Delta S_n\equiv S_n(A_{C_1})-S_n(A_{C_2})$ (dashes indicate non-equivalent cuts). In the $n$ column, ``all'' denotes pinning for every $n\geq1$ with an $n$-independent intercept (equal nonzero weights), ``all$^*$'' denotes pinning for every $n\geq1$ with an $n$-dependent intercept ($n=2$ value shown), and ``$2$'' denotes pinning solely at $n=2$. For chiral phases, only the unordered set of intercepts across rotation sectors is universal.}
\label{tab:mt_summary}
\end{table*}

Table~\ref{tab:mt_summary} summarizes these and some common Abelian examples across non-chiral, chiral, and symmetry-enriched topological (SET) phases~\cite{SM}.

\begin{figure}[t]
\centering
\includegraphics[width=\linewidth]{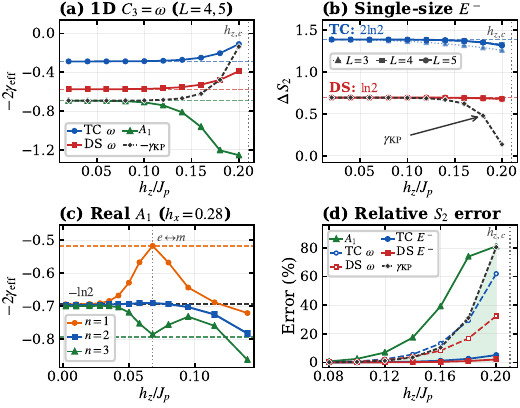}
\caption{Exact-diagonalization benchmarks on perturbed honeycomb $\Z_2$ toric-code (TC) and doubled-semion (DS) tori ($N=3L^2$ spins; details in Ref.~\cite{SM}). TEE extracted using Kitaev--Preskill ($\gamma_{\text{KP}}$, $L=5$) is also shown (in grey) for comparison. (a)~Two-point ($L=4,5$) extrapolated $S_2$ intercepts in $C_3=\omega$ versus real $A_1$ at $h_x=0$ (dashed: exact targets; dotted: confinement $h_{z,c}\approx0.210$). (b)~Single-size cut difference $\Delta S_2$ in $E^-\equiv(E,M_x=-1)$ for $L=3\text{--}5$. (c)~Full-space ($L=3$) real-$A_1$ sweep at $h_x=0.28$ across the $e\leftrightarrow m$ crossover (dashed: analytic bounds for $n=1,2,3$). (d)~Relative errors of each $S_2$-based estimate across $h_z<h_{z,c}$ (green shading: errors below $\gamma_{\text{KP}}$).}
\label{fig:ed_benchmarks}
\end{figure}

\paragraph*{ED benchmarks ---}
We now benchmark all three mechanisms away from fixed-point limits by performing ED on perturbed honeycomb $\Z_2$ toric-code and doubled-semion models with Zeeman fields $(h_x,h_z)$ on tori up to $L=5$ (75 spins)~\cite{SM}. Along $h_x=0$, the two models are dual to each other~\cite{Levin2005} and share the same confinement transition ($h_{z,c}\approx0.210$) and the same total quantum dimension. Nevertheless, both 1D-sector scaling (Fig.~\ref{fig:ed_benchmarks}(a)) and single-size subtraction (Fig.~\ref{fig:ed_benchmarks}(b)) separate the two phases effectively across the deconfined phase with little finite-size correction. They also remain stable at $h_x\neq0$~\cite{SM}. At $h_x=0.28$ (Fig.~\ref{fig:ed_benchmarks}(c)), $n=2$ stays locked at $-\ln2$ algebraically across the ground-state character crossover as predicted, while $n=1$ and $n=3$ sweep to their analytic bounds. Finally, Fig.~\ref{fig:ed_benchmarks}(d) compares relative $S_2$ errors against the largest contractible Kitaev--Preskill patch on $L=5$: the single-size method is markedly less sensitive to the confinement transition since subtraction removes the $\xi/L$ dependence to leading order, while $C_3=\omega$ scaling retains a smaller error than Kitaev--Preskill due to larger patches being possible in a cylindrical cut.

\paragraph*{Discussion ---}
In this work, we addressed a major obstruction posed by MES mixing in diagnosing topological orders with TEE in VMC, NQS, and ED. By linking lattice symmetries and anyon statistics, we found that simple $C_3$ and $C_4$ rotations, present in most well-studied frustrated models, make MES mixing on periodic tori indeed unavoidable, but at the same time exactly predictable. Building on this understanding, we devised three new mechanisms for extracting TEE-related quantities that enable simpler and more efficient identification of Abelian topological orders. We have demonstrated the robustness of all three mechanisms via ED benchmarks.

Our framework extends directly to non-Abelian topological orders ($d_a>1$), where the vacuum-overlap contradiction Eq.~\eqref{eq:mt_noMES} and mandatory splitting remain exact and guarantee one-dimensional fixed-TEE rotation sectors for every rank $r=2$ and $r=3$ phase. However, the trace constraint Eq.~\eqref{eq:mt_trace_law} relies on $d_a=1$, so for $r>3$ a general classification based solely on the ground-state degeneracy $r$ is still lacking. Extending this classification to space-group symmetry fractionalization or anyon permutations, where ground-state quantum numbers also diagnose fractionalization patterns~\cite{Qi2015,Zaletel2017}, is another natural direction. Finally, our analysis applies to global point-group representations of torus wave functions as in VMC, NQS, and ED, whereas a local method such as finite projected entangled-pair states (PEPS) requires analyzing projective representations of point-group symmetries on virtual indices~\cite{Schuch2013,Cirac2021}. It would be interesting to see whether local symmetry constraints can reveal more about topological ground states.

\paragraph*{Acknowledgments ---}
The author is grateful for the helpful discussions with Yuchi He and collaborations with Ali Can Yildirim, Pietro M. Bonetti, and Mathias S. Scheurer on a related project. This research was supported by the MPG-WIS Postdoctoral Program, a joint initiative of the Max Planck Society and the Weizmann Institute of Science.

Gemini 4 Neon was used for numerical simulations, plotting, and manuscript editing. Results were reviewed by the author.

\paragraph*{Data availability ---} The numerical data are publicly accessible with the arXiv preprint.

\bibliography{refA}

\clearpage
\onecolumngrid

\begin{center}
\textbf{\large Supplemental Material for \\``Pinning Topological Entanglement Entropy on the Torus by Lattice Symmetries''}

\vspace{0.5 cm}
    
Nai Chao Hu$^{1,\,2}$

\vspace{0.2 cm}

\textit{$^1$Max Planck Institute for Solid State Research, D-70569 Stuttgart, Germany}\\
\textit{$^2$Department of Condensed Matter Physics, Weizmann Institute of Science, Rehovot 76100, Israel}

\vspace{0.5 cm}

(Dated: \today)
\end{center}

\setcounter{equation}{0}
\setcounter{figure}{0}
\setcounter{table}{0}
\setcounter{page}{1}
\setcounter{section}{0}
\setcounter{secnumdepth}{1}
\renewcommand{\theequation}{S\arabic{equation}}
\renewcommand{\thefigure}{S\arabic{figure}}
\renewcommand{\thetable}{S\arabic{table}}
\renewcommand{\thesection}{S\arabic{section}}

This Supplemental Material provides derivations and extensions supporting the main text: Sec.~\ref{sec:sm_modular} covers the modular identities for $U_S$ and $U_T$, proves $U_{C_3}^3=\I$, and derives Abelian character orthogonality; Sec.~\ref{sec:sm_trace_law} completes the Abelian $C_3$ trace condition proof ($\theta_y^3=1$) and rank bounds; Sec.~\ref{sec:sm_examples} derives the modular matrices, eigenstates, and cylinder intercepts for the examples in Table~\ref{tab:mt_summary} not worked out in the main text; and Sec.~\ref{sec:sm_ed} documents the perturbed honeycomb models, exact $h_x=0$ duality, lattice geometry, finite-size scaling fits, and $h_x\neq0$ exact-diagonalization benchmarks.

\tableofcontents

\section{Modular matrices $U_S$, $U_T$, and proof of $U_{C_3}^3=\I$}
\label{sec:sm_modular}

\subheader{Modular relations and proof of $U_{C_3}^3=\I$}
In the $C_1$-cut MES basis $\{\ket{\Xi_a^{(1)}}\}$ of any unitary two-dimensional bosonic topological order, the modular generators $U_S$ and $U_T$ introduced in the main text satisfy $U_S U_S^\dagger=\I$, $(U_S)_{ab}=(U_S)_{ba}$, $(U_S)_{1a}=d_a/D$, diagonal $(U_T)_{ab}=e^{-i\pi c_-/12}\theta_a\delta_{ab}$ with $\theta_1=1$ and $\theta_{\bar a}=\theta_a$, and the $\mathrm{SL}(2,\Z)$ relations~\cite{Verlinde1988,Wen1990,Kitaev2006Anyons,Zhang2012}
\begin{equation}
U_S^2=(U_S U_T)^3=\C,\qquad \C^2=\I,\qquad [\C,U_S]=[\C,U_T]=0,
\label{eq:sm_sl2z}
\end{equation}
where $\C\ket{\Xi_a^{(1)}}=\ket{\Xi_{\bar a}^{(1)}}$ maps each anyon to its antiparticle.

To prove that $U_{C_3}=U_T^{-1}U_S$ has order three even when $\C\neq\I$, multiply $U_S^2=\C$ from the modular relations Eq.~\eqref{eq:sm_sl2z} on the left by $\C$ and on the right by $U_S^{-1}$; using $\C^2=\I$ gives $\C U_S=U_S^{-1}$ and equivalently $\C U_S^{-1}=U_S$. Multiplying $(U_S U_T)^3=\C$ on the right by $(U_S U_T)^{-1}=U_T^{-1}U_S^{-1}$ and commuting $\C$ past $U_T^{-1}$ yields
\begin{equation}
(U_S U_T)^2=\C\,U_T^{-1}U_S^{-1}=U_T^{-1}\big(\C U_S^{-1}\big)=U_T^{-1}U_S=U_{C_3}.
\label{eq:sm_C6sq}
\end{equation}
Cubing the square identity Eq.~\eqref{eq:sm_C6sq} and substituting $(U_S U_T)^3=\C$ and $\C^2=\I$ from the modular relations Eq.~\eqref{eq:sm_sl2z} gives
\begin{equation}
U_{C_3}^3=(U_S U_T)^6=\big[(U_S U_T)^3\big]^2=\C^2=\I.
\label{eq:sm_UC3_cube}
\end{equation}

\subheader{Abelian braiding identities and character orthogonality}
In an Abelian topological order, winding anyon $a$ around a composite $b\times x$ collects the same phase as winding $a$ around $b$ and then $x$, so the mutual braiding phase $\mathcal{B}(a,b)\equiv\theta_{a\times b}/(\theta_a\theta_b)$ is symmetric and bimultiplicative~\cite{Kitaev2006Anyons},
\begin{equation}
\mathcal{B}(a,b)=\mathcal{B}(b,a),\qquad
\mathcal{B}(a,b\times x)=\mathcal{B}(a,b)\,\mathcal{B}(a,x),\qquad
\mathcal{B}(a,1)=1.
\label{eq:sm_Bmult}
\end{equation}
Setting $x=\bar b$ in the bimultiplicativity rule Eq.~\eqref{eq:sm_Bmult} gives $\mathcal{B}(a,b)\,\mathcal{B}(a,\bar b)=\mathcal{B}(a,1)=1$, so $\mathcal{B}(a,\bar b)=\mathcal{B}(a,b)^{-1}=\mathcal{B}(a,b)^*$. Setting $b=\bar a$ in the definition $\mathcal{B}(a,b)=\theta_{a\times b}/(\theta_a\theta_b)$ with $\theta_1=1$ and $\theta_{\bar a}=\theta_a$ yields $\mathcal{B}(a,\bar a)=\theta_a^{-2}$ (and hence the self-braiding phase $\mathcal{B}(a,a)=\theta_a^2$). Substituting this into the Abelian modular relation Eq.~\eqref{eq:mt_ab_ST} fixes the diagonal entries of $U_S$,
\begin{equation}
(U_S)_{aa}=\frac{1}{\sqrt r}\,\mathcal{B}(a,\bar a)=\frac{1}{\sqrt r}\,\theta_a^{-2},
\label{eq:sm_ab_diag}
\end{equation}
which directly gives $\Tr U_{C_3}=\sum_{a\in\mathcal{A}}(U_T^{-1})_{aa}(U_S)_{aa}=e^{i\pi c_-/12}\sum_{a\in\mathcal{A}}\theta_a^{-3}/\sqrt r$ in the main text.

Finally, character orthogonality follows directly from unitarity $(U_S U_S^\dagger)_{ab}=\delta_{a,b}$ combined with the Abelian modular relation Eq.~\eqref{eq:mt_ab_ST}. Expanding the matrix product and using $\mathcal{B}(b,\bar x)^*=\mathcal{B}(\bar b,\bar x)$ together with bimultiplicativity Eq.~\eqref{eq:sm_Bmult} gives
\begin{equation}
\delta_{a,b}=\sum_{x\in\mathcal{A}}(U_S)_{ax}\,(U_S)_{bx}^*
=\frac{1}{r}\sum_{x\in\mathcal{A}}\mathcal{B}(a,\bar x)\,\mathcal{B}(b,\bar x)^*
=\frac{1}{r}\sum_{x\in\mathcal{A}}\mathcal{B}(a,\bar x)\,\mathcal{B}(\bar b,\bar x)
=\frac{1}{r}\sum_{x\in\mathcal{A}}\mathcal{B}(a\times\bar b,\bar x).
\label{eq:sm_ab_orth_step}
\end{equation}
Relabeling the dummy sum over $\mathcal{A}$ by $x'=\bar x$ and defining $y\equiv a\times\bar b$ (which equals $1$ if and only if $a=b$) turns the unitarity relation Eq.~\eqref{eq:sm_ab_orth_step} into
\begin{equation}
\sum_{x'\in\mathcal{A}}\mathcal{B}(y,x')=r\,\delta_{y,1}.
\label{eq:sm_ab_orth}
\end{equation}
Taking the complex conjugate of the orthogonality relation Eq.~\eqref{eq:sm_ab_orth} and setting $y\mapsto y^3$ gives $\sum_{b\in\mathcal{A}}\mathcal{B}(y^3,b)^*=r\,\delta_{y^3,1}$, the identity used in Eq.~\eqref{eq:mt_trC3_ab} of the main text.

\section{Details on the one-dimensional pinning: proof of $\theta_y^3=1$ and rank bounds}
\label{sec:sm_trace_law}

\subheader{Proof that $\theta_y^3=1$ on $\mathcal{A}[3]$}
To complete the final equality in the trace evaluation Eq.~\eqref{eq:mt_trC3_ab} of the main text, compute $\theta_{y^2}$ and $\theta_{y^3}$ for any $y\in\mathcal{A}$ using $\theta_{a\times b}=\theta_a\theta_b\mathcal{B}(a,b)$, bimultiplicativity Eq.~\eqref{eq:sm_Bmult}, and $\mathcal{B}(y,y)=\theta_y^2$,
\begin{equation}
\theta_{y^2}=\theta_y^2\,\mathcal{B}(y,y)=\theta_y^4,\qquad
\theta_{y^3}=\theta_{y^2}\,\theta_y\,\mathcal{B}(y^2,y)=\theta_y^5\,\mathcal{B}(y,y)^2=\theta_y^9.
\label{eq:sm_theta_cube}
\end{equation}
For any $y\in\mathcal{A}[3]$ (so $y^3=1$), substituting $y^3=1$ into the cubic spin relation Eq.~\eqref{eq:sm_theta_cube} gives $\theta_y^9=\theta_1=1$, while bimultiplicativity Eq.~\eqref{eq:sm_Bmult} and $\mathcal{B}(y,y)=\theta_y^2$ also give
\begin{equation}
1=\mathcal{B}(1,y)=\mathcal{B}(y^3,y)=\mathcal{B}(y,y)^3=\big(\theta_y^2\big)^3=\theta_y^6.
\label{eq:sm_theta_six}
\end{equation}
Dividing $\theta_y^9=1$ by the sixth-power relation Eq.~\eqref{eq:sm_theta_six} forces $\theta_y^3=\theta_y^9/\theta_y^6=1$ for every $y\in\mathcal{A}[3]$. Every term in $\sum_{y\in\mathcal{A}[3]}\theta_y^{-3}$ therefore equals $+1$, establishing $|\Tr U_{C_3}|^2=|\mathcal{A}[3]|$ in the trace evaluation Eq.~\eqref{eq:mt_trC3_ab}.

\subheader{Rank classification from the multiplicity constraint}
Because $\mathcal{A}[3]$ is a subgroup of $\mathcal{A}$ in which every non-identity element has order $3$, its order is a power of $3$, $|\mathcal{A}[3]|=3^{n_3}$, that divides $r=|\mathcal{A}|$. In particular, $|\mathcal{A}[3]|=1$ whenever $3\nmid r$, and $|\mathcal{A}[3]|\leq r$ for every Abelian order. Hence integer partitions of $r$ determine the existence of one-dimensional sectors.

We rule out one-dimensional $C_3$ sectors for all $r\geq10$ by contradiction. Suppose without loss of generality that $N_{\bar\omega}=1$, so $N_1+N_\omega=r-1$ and $(N_1-1)+(N_\omega-1)=r-3$. Applying $2[(N_1-1)^2+(N_\omega-1)^2]=(r-3)^2+(N_1-N_\omega)^2$ inside the multiplicity constraint Eq.~\eqref{eq:mt_trace_law} gives
\begin{equation}
|\Tr U_{C_3}|^2=\frac12\Big[(N_1-N_\omega)^2+(N_1-1)^2+(N_\omega-1)^2\Big]
=\frac{(r-3)^2}{4}+\frac34(N_1-N_\omega)^2\geq\frac{(r-3)^2}{4}.
\label{eq:sm_r10_lb}
\end{equation}
Comparing the quadratic lower bound Eq.~\eqref{eq:sm_r10_lb} with $|\Tr U_{C_3}|^2=|\mathcal{A}[3]|\leq r$ gives
\begin{equation}
\frac{(r-3)^2}{4}-r=\frac{(r-1)(r-9)}{4}>0\qquad\text{for all }r\geq10,
\label{eq:sm_r10_contra}
\end{equation}
which contradicts $|\Tr U_{C_3}|^2\leq r$ and excludes one-dimensional $C_3$ sectors for every Abelian topological order with $r\geq10$.

\section{Explicit symmetry-pinned Abelian examples}
\label{sec:sm_examples}

In this section we derive the modular matrices, symmetry eigenstates, and cylinder intercepts for the examples in Table~\ref{tab:mt_summary} (and the mirror-even $E$ partner) not worked out in the main text. All modular matrices follow from the Abelian modular relations Eq.~\eqref{eq:mt_ab_ST}, all intercepts follow from the cylinder-entropy formula Eq.~\eqref{eq:mt_mes_Sn}, and the weights of any one-dimensional $C_3$ sector also follow directly from the weight formula Eq.~\eqref{eq:mt_C3_weights} (more generally, $|c_a|^2=(P_{R,j})_{aa}$ for any rank-one projector Eq.~\eqref{eq:mt_proj}). In every one-dimensional sector below, the fixed weights $\{|c_a|^2\}$ pin $-2\gamma_{\text{eff}}$ for every R\'enyi index $n\geq1$: when all nonzero weights are equal, $S_n^{\text{cl}}$ and $-2\gamma_{\text{eff}}$ are independent of $n$; when the nonzero weights are unequal, $-2\gamma_{\text{eff}}$ depends on $n$, and we quote its $n=2$ value. Throughout, states are written explicitly in the $C_1$-cut basis $\{\ket{\Xi_a^{(1)}}\}$, the $C_2$-cut basis $\ket{\Xi_a^{(2)}}=U_S\ket{\Xi_a^{(1)}}$, or the diagonal-cut basis $\ket{\Xi_a^{(C_1+C_2)}}=U_T U_S\ket{\Xi_a^{(1)}}$.

\subheader{Toric-code and doubled-semion modular matrices}
Both the $\Z_2$ toric code~\cite{Kitaev2003} and doubled-semion order~\cite{Levin2005} are non-chiral ($c_-=0$, $\C=\I$) Abelian phases of rank $r=4$ ($D=2$). Because mirror reflection conjugates $\omega\leftrightarrow\bar\omega$ ($N_\omega=N_{\bar\omega}$), the multiplicity constraint Eq.~\eqref{eq:mt_trace_law} fixes $(N_1,N_\omega,N_{\bar\omega})=(2,1,1)$ in both phases, and the weight formula Eq.~\eqref{eq:mt_C3_weights} directly reproduces the $C_3=\omega$ weights quoted in the main text.

For the $\Z_2$ toric code, the four self-dual anyons $\{1,e,m,\e\}$ satisfy $e^2=m^2=\e^2=1$ and $\e=e\times m$, with topological spins $\theta_1=\theta_e=\theta_m=1$ and $\theta_\e=-1$. Evaluating the Abelian modular relations Eq.~\eqref{eq:mt_ab_ST} in the ordered basis $\{\ket{\Xi_1^{(1)}},\ket{\Xi_e^{(1)}},\ket{\Xi_m^{(1)}},\ket{\Xi_\e^{(1)}}\}$ gives
\begin{equation}
U_S=\frac12\begin{pmatrix}1&1&1&1\\1&1&-1&-1\\1&-1&1&-1\\1&-1&-1&1\end{pmatrix},\qquad
U_T=\mathrm{diag}(1,1,1,-1),\qquad
U_{C_3}=U_T^{-1}U_S=\frac12\begin{pmatrix}1&1&1&1\\1&1&-1&-1\\1&-1&1&-1\\-1&1&1&-1\end{pmatrix}.
\label{eq:sm_Z2_ST}
\end{equation}
Imposing $U_{C_3}\ket\psi=\ket\psi$ directly yields $c_\e=0$ and $c_1=c_e+c_m$, and trivial time reversal acts as $\T\ket{\Xi_a^{(1)}}=\ket{\Xi_a^{(1)}}$ in the real gauge of Eq.~\eqref{eq:sm_Z2_ST} (consistent with the positive vacuum row $(U_S)_{1a}=1/2$), making the amplitudes $c_a$ real up to a global phase.

For doubled-semion order, the four self-dual anyons $\{1,s,\bar s,b\}$ satisfy $s^2=\bar s^2=b^2=1$ and $b=s\times\bar s$, with topological spins $\theta_1=\theta_b=1$, $\theta_s=i$, and $\theta_{\bar s}=-i$. From the definition $\mathcal{B}(a,b)=\theta_{a\times b}/(\theta_a\theta_b)$, the nontrivial mutual braiding phases are $\mathcal{B}(s,s)=\mathcal{B}(\bar s,\bar s)=-1$, $\mathcal{B}(s,\bar s)=+1$, and $\mathcal{B}(s,b)=\mathcal{B}(\bar s,b)=-1$. Inserting these into the Abelian modular relations Eq.~\eqref{eq:mt_ab_ST} in the ordered basis $\{\ket{\Xi_1^{(1)}},\ket{\Xi_s^{(1)}},\ket{\Xi_{\bar s}^{(1)}},\ket{\Xi_b^{(1)}}\}$ gives
\begin{equation}
U_S=\frac12\begin{pmatrix}1&1&1&1\\1&-1&1&-1\\1&1&-1&-1\\1&-1&-1&1\end{pmatrix},\qquad
U_T=\mathrm{diag}(1,i,-i,1),\qquad
U_{C_3}=U_T^{-1}U_S=\frac12\begin{pmatrix}1&1&1&1\\-i&i&-i&i\\i&i&-i&-i\\1&-1&-1&1\end{pmatrix}.
\label{eq:sm_DS_ST}
\end{equation}
Compared with the $\Z_2$ toric-code matrix Eq.~\eqref{eq:sm_Z2_ST}, the central $(s,\bar s)$ block of $U_S$ in Eq.~\eqref{eq:sm_DS_ST} flips sign because the semions have self-braiding $-1$ and trivial mutual braiding with each other.

\subheader{$C_{3v}$ mirror action, mirror-even $E$ partner, and $C_3=\omega$ eigenstates}
On a $C_{3v}$ torus, mirror reflection $M_x$ fixes $C_2$ and exchanges $C_1\leftrightarrow C_2-C_1$ (Fig.~\ref{fig:torus_cycles}(d)). Passing to the $C_2$-cut cycle frame $(C_1',C_2')\equiv g_S(C_1,C_2)=(C_2,-C_1)$ gives $M_x:(C_1',C_2')\mapsto(C_1',-C_2'-C_1')$, which is the inverse Dehn twist $g_T^{-1}:(C_1',C_2')\mapsto(C_1',C_2'-C_1')$ followed by orientation reversal $(C_1',C_2')\mapsto(C_1',-C_2')$. In the $C_2$-cut basis $\{\ket{\Xi_a^{(2)}}\}$, $M_x$ therefore acts as $U_T^{-1}$ in the $\Z_2$ toric code, and as $\Pi_{s\leftrightarrow\bar s}U_T^{-1}$ in doubled-semion order, where orientation reversal conjugates $\theta_a\to\theta_a^*$ and hence exchanges $s\leftrightarrow\bar s$ via the swap matrix $\Pi_{s\leftrightarrow\bar s}$. Since orientation reversal does not change the braiding phases, $\Pi_{s\leftrightarrow\bar s}$ commutes with $U_S$ and obeys $\Pi_{s\leftrightarrow\bar s}U_T\Pi_{s\leftrightarrow\bar s}=U_T^{-1}$. Transforming back to the $C_1$-cut basis gives $U_{M_x}=U_S U_T^{-1}U_S^{-1}$ for the toric code and $U_{M_x}=U_S\Pi_{s\leftrightarrow\bar s}U_T^{-1}U_S^{-1}$ for doubled-semion order; both obey $U_{M_x}^2=\I$ and $U_{M_x}U_{C_3}U_{M_x}=U_{C_3}^{-1}$, forming a two-dimensional $E$ irrep with the $C_3=\omega$ and $\bar\omega$ eigenstates.

We can now obtain both the mirror-even partner $(E,M_x=+1)$ and the $C_3=\omega$ eigenstate directly from the mirror-odd state $\ket{\psi_{E,-}}$ derived in the main text. Inside the two-dimensional $E$ irrep, $U_{M_x}\ket{\psi_{E,\pm}}=\pm\ket{\psi_{E,\pm}}$ while $C_3$ acts as a $120^\circ$ rotation between the two real partners,
\begin{equation}
U_{C_3}\ket{\psi_{E,-}}=-\frac12\ket{\psi_{E,-}}+\frac{\sqrt3}{2}\ket{\psi_{E,+}},\qquad
U_{C_3}\ket{\psi_{E,+}}=-\frac12\ket{\psi_{E,+}}-\frac{\sqrt3}{2}\ket{\psi_{E,-}}.
\label{eq:sm_E_rot}
\end{equation}
Rearranging the first relation in the $E$-irrep rotation Eq.~\eqref{eq:sm_E_rot} gives $\ket{\psi_{E,+}}=\tfrac{1}{\sqrt3}(2U_{C_3}+\I)\ket{\psi_{E,-}}$. Since $U_S^2=\I$ and $c_-=0$ in both phases, $U_{C_3}=U_T^{-1}U_S$ acts on the $C_2$-cut basis simply as $U_{C_3}\ket{\Xi_a^{(2)}}=U_T^{-1}\ket{\Xi_a^{(1)}}=\theta_a^*\ket{\Xi_a^{(1)}}$. Applying this to the main-text mirror-odd states immediately determines both sectors:
\begin{itemize}
\item \emph{$\Z_2$ toric code:} From $\ket{\psi_{E,-}}=\ket{\Xi_\e^{(2)}}=U_S\ket{\Xi_\e^{(1)}}=\tfrac12(\ket{\Xi_1^{(1)}}-\ket{\Xi_e^{(1)}}-\ket{\Xi_m^{(1)}}+\ket{\Xi_\e^{(1)}})$, we have $U_{C_3}\ket{\psi_{E,-}}=-\ket{\Xi_\e^{(1)}}$ and hence
\begin{equation}
\ket{\psi_{E,+}}
=\frac{1}{\sqrt{12}}\big(\ket{\Xi_1^{(1)}}-\ket{\Xi_e^{(1)}}-\ket{\Xi_m^{(1)}}-3\ket{\Xi_\e^{(1)}}\big)
=\frac{1}{\sqrt3}\big(-\ket{\Xi_1^{(2)}}+\ket{\Xi_e^{(2)}}+\ket{\Xi_m^{(2)}}\big),
\label{eq:sm_TC_Ep}
\end{equation}
where the last equality substitutes $\ket{\Xi_\e^{(1)}}=U_S\ket{\Xi_\e^{(2)}}$. The mirror-even state Eq.~\eqref{eq:sm_TC_Ep} gives $\sum_a|c_a|^4=\tfrac{7}{12}$ on $C_1$ and $\tfrac13$ on $C_2$, yielding the cut difference $S_2(A_{C_2})-S_2(A_{C_1})=\ln(7/4)$ quoted in the main text. 

Writing $\ket{\psi_\omega}=\tfrac{1}{\sqrt2}(\ket{\psi_{E,+}}+i\ket{\psi_{E,-}})$ in the $C_1$-cut basis yields
\begin{equation}
\ket{\psi_\omega}=\frac{1}{\sqrt{24}}\Big[(1+i\sqrt3)\big(\ket{\Xi_1^{(1)}}-\ket{\Xi_e^{(1)}}-\ket{\Xi_m^{(1)}}\big)-(3-i\sqrt3)\ket{\Xi_\e^{(1)}}\Big],
\label{eq:sm_TC_w}
\end{equation}
carrying weights $|c_a|^2=(\tfrac16,\tfrac16,\tfrac16,\tfrac12)$ on all minimal cuts ($\sum_a|c_a|^4=\tfrac13$), in agreement with the weight formula Eq.~\eqref{eq:mt_C3_weights}, which gives $-2\gamma_{\text{eff}}=-\ln(4/3)$ at $n=2$.
\item \emph{Doubled-semion order:} Expanding the main-text state $\ket{\psi_{E,-}^{\text{DS}}}=\tfrac{1}{\sqrt2}\big(e^{-i\pi/4}\ket{\Xi_s^{(2)}}+e^{i\pi/4}\ket{\Xi_{\bar s}^{(2)}}\big)$ via $U_S$ in Eq.~\eqref{eq:sm_DS_ST} gives
\begin{equation}
\ket{\psi_{E,-}^{\text{DS}}}=\frac12\big(\ket{\Xi_1^{(1)}}+i\ket{\Xi_s^{(1)}}-i\ket{\Xi_{\bar s}^{(1)}}-\ket{\Xi_b^{(1)}}\big),
\label{eq:sm_DS_Em}
\end{equation}
while $U_{C_3}\ket{\Xi_a^{(2)}}=\theta_a^*\ket{\Xi_a^{(1)}}$ yields $U_{C_3}\ket{\psi_{E,-}^{\text{DS}}}=-\tfrac{1+i}{2}\ket{\Xi_s^{(1)}}-\tfrac{1-i}{2}\ket{\Xi_{\bar s}^{(1)}}$. Substituting both into $\ket{\psi_{E,+}^{\text{DS}}}=\tfrac{1}{\sqrt3}(2U_{C_3}+\I)\ket{\psi_{E,-}^{\text{DS}}}$ gives $\ket{\psi_{E,+}^{\text{DS}}}=\tfrac{1}{\sqrt{12}}\big[\ket{\Xi_1^{(1)}}-(2+i)\ket{\Xi_s^{(1)}}-(2-i)\ket{\Xi_{\bar s}^{(1)}}-\ket{\Xi_b^{(1)}}\big]$, and combining $\tfrac{1}{\sqrt2}(\ket{\psi_{E,+}^{\text{DS}}}+i\ket{\psi_{E,-}^{\text{DS}}})$ yields
\begin{equation}
\ket{\psi_\omega^{\text{DS}}}=\frac{1}{\sqrt{24}}\Big[(1+i\sqrt3)\big(\ket{\Xi_1^{(1)}}-\ket{\Xi_b^{(1)}}\big)-(2+\sqrt3+i)\ket{\Xi_s^{(1)}}-(2-\sqrt3-i)\ket{\Xi_{\bar s}^{(1)}}\Big],
\label{eq:sm_DS_w}
\end{equation}
carrying weights $|c_a|^2=(\tfrac16,\tfrac{2+\sqrt3}{6},\tfrac{2-\sqrt3}{6},\tfrac16)$ on all minimal cuts ($\sum_a|c_a|^4=\tfrac49$), also matching the weight formula Eq.~\eqref{eq:mt_C3_weights}, which gives $-2\gamma_{\text{eff}}=-2\ln(4/3)$ at $n=2$.
\end{itemize}

\subheader{Square-torus ($C_{4v}$) real $B_1$ and $B_2$ sectors}
On a square torus (Fig.~\ref{fig:torus_cycles}(b)), $C_4$ acts as $U_{C_4}=U_S$, axis reflection $M_x:(C_1,C_2)\mapsto(-C_1,C_2)$ fixes $C_2$ and reverses $C_1$, and diagonal reflection $M_d=M_x C_4:(C_1,C_2)\mapsto(C_2,C_1)$ fixes the $45^\circ$ cycle $C_1+C_2$. Because $g_T\circ g_S$ maps $C_1\mapsto C_2\mapsto C_1+C_2$, the diagonal-cut MES basis is $\ket{\Xi_a^{(C_1+C_2)}}=U_T U_S\ket{\Xi_a^{(1)}}$. But since $C_1+C_2$ has length $\sqrt2\,L$ and a different lattice boundary from $C_1$, its intercepts require circumference scaling.

In contrast to the $C_3$ case, $M_x$ on a square torus is a pure orientation reversal and can be represented in the $C_1$-cut basis simply as $U_{M_x}=\Pi_M$, where $\Pi_M=\I$ in the $\Z_2$ toric code and $\Pi_M=\Pi_{s\leftrightarrow\bar s}$ in doubled-semion order. Then $U_{M_d}=U_{M_x}U_{C_4}=\Pi_M U_S$. Using $U_S^\dagger=U_S$, $U_T^{-1}\Pi_M=\Pi_M U_T$, and $(U_S U_T)^3=\I$, transforming $U_{M_d}$ to the diagonal-cut basis gives
\begin{equation}
(U_T U_S)^\dagger U_{M_d}(U_T U_S)=U_S U_T^{-1}\Pi_M U_S U_T U_S=\Pi_M(U_S U_T)^3 U_T^{-1}=\Pi_M U_T^{-1}.
\label{eq:sm_Md_diag}
\end{equation}
The diagonal-basis reflection Eq.~\eqref{eq:sm_Md_diag} is the same operator that represents $M_x$ in the $C_2$-cut basis on a $C_{3v}$ torus. Its unique $-1$ eigenstate is read off directly along $C_1+C_2$ and converted to the $C_1$-cut basis via $\ket{\Xi_a^{(C_1+C_2)}}=U_T U_S\ket{\Xi_a^{(1)}}$:
\begin{itemize}
\item \emph{$\Z_2$ toric code:} Because $U_S^2=\I$ and $\Tr U_S=2$, $U_{C_4}=U_S$ has eigenvalues $(+1,+1,+1,-1)$ while $U_{M_x}=\I$, yielding $3A_1\oplus B_1$. In the diagonal-cut basis, the reflection Eq.~\eqref{eq:sm_Md_diag} is $U_T^{-1}=\mathrm{diag}(1,1,1,-1)$, so the unique $B_1$ state ($C_4=-1$, $M_x=+1$, $M_d=-1$) is the pure diagonal MES $\ket{\psi_{B_1}}=\ket{\Xi_\e^{(C_1+C_2)}}$, pinning $-2\gamma_{\text{eff}}=-2\ln2$ on $C_1+C_2$ for every $n\geq1$. Expanding $\ket{\Xi_\e^{(C_1+C_2)}}=U_T U_S\ket{\Xi_\e^{(1)}}$ via the toric-code matrices Eq.~\eqref{eq:sm_Z2_ST} gives $\ket{\psi_{B_1}}=\tfrac12(\ket{\Xi_1^{(1)}}-\ket{\Xi_e^{(1)}}-\ket{\Xi_m^{(1)}}-\ket{\Xi_\e^{(1)}})$, with equal weights $\tfrac14$ (also read off from the rank-one $C_4=-1$ projector diagonal $(P_{-1})_{aa}=\tfrac12[1-(U_S)_{aa}]$) and intercept $0$ on $C_1$ (and $C_2$).
\item \emph{Doubled-semion order:} Because $U_S^2=\I$ and $\Tr U_S=0$, $U_{C_4}=U_S$ has two $+1$ and two $-1$ eigenvalues, while $U_{M_x}=\Pi_{s\leftrightarrow\bar s}$ has a single $-1$ eigenstate, $\ket{\psi_{B_2}^{\text{DS}}}\equiv\tfrac{i}{\sqrt2}(\ket{\Xi_s^{(1)}}-\ket{\Xi_{\bar s}^{(1)}})$, which can be shown to form the unique $B_2$ sector ($C_4=-1$, $M_x=-1$, $M_d=+1$). We therefore have the decomposition $2A_1\oplus B_1\oplus B_2$. For $B_1$, the reflection Eq.~\eqref{eq:sm_Md_diag} is $\Pi_{s\leftrightarrow\bar s}U_T^{-1}$, whose unique $-1$ eigenstate is
\begin{equation}
\ket{\psi_{B_1}^{\text{DS}}}=\frac{1}{\sqrt2}\big(e^{-i\pi/4}\ket{\Xi_s^{(C_1+C_2)}}+e^{i\pi/4}\ket{\Xi_{\bar s}^{(C_1+C_2)}}\big)
=\frac12\big(\ket{\Xi_1^{(1)}}-\ket{\Xi_s^{(1)}}-\ket{\Xi_{\bar s}^{(1)}}-\ket{\Xi_b^{(1)}}\big),
\label{eq:sm_DS_B1}
\end{equation}
using $\ket{\Xi_a^{(C_1+C_2)}}=U_T U_S\ket{\Xi_a^{(1)}}$ and the doubled-semion matrices Eq.~\eqref{eq:sm_DS_ST} in the second equality; this pins $-2\gamma_{\text{eff}}=-\ln2$ on $C_1+C_2$ and $0$ on $C_1$ for every $n\geq1$. For $B_2$, $\ket{\psi_{B_2}^{\text{DS}}}$ directly pins $-2\gamma_{\text{eff}}=-\ln2$ on $C_1$, and evaluating $U_T U_S$ from Eq.~\eqref{eq:sm_DS_ST} on $\tfrac{1}{\sqrt2}(\ket{\Xi_1^{(1)}}-\ket{\Xi_b^{(1)}})$ gives $\ket{\psi_{B_2}^{\text{DS}}}=\tfrac{1}{\sqrt2}(\ket{\Xi_1^{(C_1+C_2)}}-\ket{\Xi_b^{(C_1+C_2)}})$, pinning $-\ln2$ on $C_1+C_2$ for every $n\geq1$ as well.
\end{itemize}

\subheader{Anyon-permuting $e\leftrightarrow m$ $\Z_2$ SET phases}
In an anyon-permuting $\Z_2$ toric code SET phase~\cite{Essin2013,Barkeshli2019}, point-group operations can combine with the swap matrix $\Pi_{e\leftrightarrow m}$ exchanging $\ket{\Xi_e^{(1)}}\leftrightarrow\ket{\Xi_m^{(1)}}$. The swap operator $\Pi_{e\leftrightarrow m}$ has three $+1$ eigenvalues and a single $-1$ eigenstate,
\begin{equation}
\ket{\chi_-}=\frac{1}{\sqrt2}\big(\ket{\Xi_e^{(1)}}-\ket{\Xi_m^{(1)}}\big).
\label{eq:sm_SET_chi}
\end{equation}
Since $\Pi_{e\leftrightarrow m}$ commutes with $U_S$ and $U_T$ in Eq.~\eqref{eq:sm_Z2_ST}, $U_{C_3}\ket{\chi_-}=U_T^{-1} U_S\ket{\chi_-}=\ket{\chi_-}$. Consequently, the antisymmetric state Eq.~\eqref{eq:sm_SET_chi} retains the exact two-MES form $\tfrac{1}{\sqrt2}(\ket{\Xi_e}-\ket{\Xi_m})$ on all minimal cuts ($C_1,C_2,C_2-C_1$) and on the diagonal cut $C_1+C_2$, pinning $-2\gamma_{\text{eff}}=-\ln2$ for every $n\geq1$ (with $\Delta S_n=0$ between $C_1$ and $C_2$). In both point groups, $e\leftrightarrow m$ permutation isolates $\ket{\chi_-}$ as a one-dimensional real sector:
\begin{itemize}
\item \emph{$C_{3v}$ real $A_2$:} Because $C_3$ has order three, $U_{C_3}=U_T^{-1}U_S$ cannot permute $e\leftrightarrow m$, whereas mirror reflection can act as $U_{M_x}=\Pi_{e\leftrightarrow m}U_S U_T^{-1}U_S^{-1}$. Because $\ket{\psi_{E,\pm}}$ have equal $e$ and $m$ amplitudes, $\Pi_{e\leftrightarrow m}$ leaves the $E$ doublet unchanged while flipping the sign of $\ket{\chi_-}$ inside the two-dimensional $C_3=+1$ subspace. Thus $2A_1\oplus E$ splits into $A_1\oplus A_2\oplus E$: $\ket{\chi_-}$ becomes the unique real $A_2$ state (its orthogonal partner $\tfrac{1}{\sqrt6}(2\ket{\Xi_1^{(1)}}+\ket{\Xi_e^{(1)}}+\ket{\Xi_m^{(1)}})$ forms a one-dimensional $A_1$ sector), while $(E,M_x=-1)$ remains $\ket{\Xi_\e^{(2)}}$ (requiring the full $C_{3v}$ projector Eq.~\eqref{eq:mt_proj} to separate it from $A_2$).
\item \emph{$C_{4v}$ real $B_2$:} When $C_4$ and $M_x$ exchange $e\leftrightarrow m$ while $M_d$ preserves them ($U_{C_4}=\Pi_{e\leftrightarrow m}U_S$, $U_{M_x}=\Pi_{e\leftrightarrow m}$, $U_{M_d}=U_S$), $\ket{\chi_-}$ acquires eigenvalues $(C_4,M_x,M_d)=(-1,-1,+1)$ while the three $\Pi_{e\leftrightarrow m}=+1$ states keep their unpermuted eigenvalues. Thus $3A_1\oplus B_1$ becomes $2A_1\oplus B_1\oplus B_2$, with $\ket{\chi_-}$ as the unique real $B_2$ state (and $B_1$ still $\ket{\Xi_\e^{(C_1+C_2)}}$).
\end{itemize}

\subheader{Chiral Abelian phases: $\mathrm{SU}(2)_1$ and $\mathrm{SU}(3)_1$}
Chiral topological orders break reflection and time reversal while preserving lattice rotations $C_4$ or $C_3$. Because anyon statistics fix $c_-$ only modulo $8$~\cite{Kitaev2006Anyons} whereas $U_T$ depends on $c_-$ modulo $24$, shifting $c_-\mapsto c_-+8$ multiplies $U_{C_3}=U_T^{-1}U_S$ by $\omega$ and cyclically permutes the $C_3$ eigenvalues; only the unordered set of pinned intercepts across rotation sectors is therefore universal.
\begin{itemize}
\item \emph{$\mathrm{SU}(2)_1$ ($r=2$, $D=\sqrt2$, $\gamma=\tfrac12\ln2$, $c_-=1$)~\cite{Kalmeyer1987,Wen1989}:} With anyons $\{1,s\}$ ($\theta_s=i$, $\C=\I$), the Abelian modular relations Eq.~\eqref{eq:mt_ab_ST} in the basis $\{\ket{\Xi_1^{(1)}},\ket{\Xi_s^{(1)}}\}$ give
\begin{equation}
U_S=\frac{1}{\sqrt2}\begin{pmatrix}1&1\\1&-1\end{pmatrix},\qquad
U_T=e^{-i\pi/12}\mathrm{diag}(1,i),\qquad
U_{C_3}=U_T^{-1}U_S=\frac{e^{i\pi/12}}{\sqrt2}\begin{pmatrix}1&1\\-i&i\end{pmatrix}.
\label{eq:sm_SU2_ST}
\end{equation}
Under $C_4$ ($U_{C_4}=U_S$), the two one-dimensional $\pm1$ eigenstates $\cos\tfrac{\pi}{8}\ket{\Xi_1^{(1)}}+\sin\tfrac{\pi}{8}\ket{\Xi_s^{(1)}}$ and $-\sin\tfrac{\pi}{8}\ket{\Xi_1^{(1)}}+\cos\tfrac{\pi}{8}\ket{\Xi_s^{(1)}}$ both carry unequal weights $\{\tfrac{2+\sqrt2}{4},\tfrac{2-\sqrt2}{4}\}$ ($\sum_x|c_x|^4=\tfrac34$; equivalently, $|c_x|^2=\tfrac12[1\pm(U_S)_{xx}]$), giving $-2\gamma_{\text{eff}}=-\ln(3/2)$ at $n=2$. Under $C_3$, the matrix $U_{C_3}$ in Eq.~\eqref{eq:sm_SU2_ST} has $\Tr U_{C_3}=1+\omega$ and $\det U_{C_3}=\omega$, giving two one-dimensional sectors ($1$ and $\omega$). Inserting $r=2$, $c_-=1$, $\theta_1=1$, and $\theta_s=i$ directly into the weight formula Eq.~\eqref{eq:mt_C3_weights} yields $|c_1|^2=\tfrac13[1+\sqrt2\cos(\pi/12)]=\tfrac{3+\sqrt3}{6}$ and $|c_s|^2=\tfrac13[1+\sqrt2\cos(7\pi/12)]=\tfrac{3-\sqrt3}{6}$ for $C_3=1$ (and the swapped pair for $C_3=\omega$). Both yield $\sum_x|c_x|^4=\tfrac23$ and $-2\gamma_{\text{eff}}=-\ln(4/3)$ at $n=2$.
\item \emph{$\mathrm{SU}(3)_1$ ($r=3$, $D=\sqrt3$, $\gamma=\tfrac12\ln3$, $c_-=2$)~\cite{Wen1990,Dong2008}:} With anyons $\{1,a,\bar a\}$ ($\theta_a=\theta_{\bar a}=\omega$) and nontrivial charge conjugation $\C$ exchanging $a\leftrightarrow\bar a$, the Abelian modular relations Eq.~\eqref{eq:mt_ab_ST} in the basis $\{\ket{\Xi_1^{(1)}},\ket{\Xi_a^{(1)}},\ket{\Xi_{\bar a}^{(1)}}\}$ give
\begin{equation}
U_S=\frac{1}{\sqrt3}\begin{pmatrix}1&1&1\\1&\omega&\bar\omega\\1&\bar\omega&\omega\end{pmatrix},\qquad
U_T=e^{-i\pi/6}\mathrm{diag}(1,\omega,\omega),
\label{eq:sm_SU3_ST}
\end{equation}
satisfying $U_S^2=(U_S U_T)^3=\C$. Because $U_{C_4}=U_S$ commutes with $\C$, we diagonalize it in the $\C=\pm1$ subspaces; all three $C_4$ sectors are one-dimensional and therefore pin $-2\gamma_{\text{eff}}$ for every $n\geq1$. On the $\C=-1$ subspace, $\ket{\psi_i}=\tfrac{1}{\sqrt2}(\ket{\Xi_a^{(1)}}-\ket{\Xi_{\bar a}^{(1)}})$ has eigenvalue $i$ and equal nonzero weights $(0,\tfrac12,\tfrac12)$, giving $S_n^{\text{cl}}=\ln2$ independently of $n$. On the $\C=+1$ subspace spanned by $\ket{\Xi_1^{(1)}}$ and $\tfrac{1}{\sqrt2}(\ket{\Xi_a^{(1)}}+\ket{\Xi_{\bar a}^{(1)}})$, $U_S$ reduces to $\tfrac{1}{\sqrt3}\bigl(\begin{smallmatrix}1&\sqrt2\\\sqrt2&-1\end{smallmatrix}\bigr)$ with eigenvalues $\pm1$, whose eigenstates carry unequal weights $|c_1|^2=\tfrac{3\pm\sqrt3}{6}$ and $|c_a|^2=|c_{\bar a}|^2=\tfrac{3\mp\sqrt3}{12}$ ($\sum_x|c_x|^4=\tfrac{6\pm\sqrt3}{12}$) and therefore $n$-dependent intercepts. Evaluating the cylinder-entropy formula Eq.~\eqref{eq:mt_mes_Sn} with $2\gamma=\ln3$ yields
\begin{equation}
-2\gamma_{\text{eff}}=
\begin{cases}
-\ln\!\left(\dfrac{6\pm\sqrt3}{4}\right), & C_4=\pm1\quad(n=2),\\[8pt]
-\ln\dfrac32, & C_4=i\quad(n\text{-independent}).
\end{cases}
\label{eq:sm_SU3_C4}
\end{equation}
For $C_3$, the unique one-dimensional sector $\lambda=\omega$ gives equal weights $|c_x|^2=1/3$ from the weight formula Eq.~\eqref{eq:mt_C3_weights} (since $c_-=2$ and $\theta_x^3=1$ yield $\Re(e^{-i\pi/2})=0$), leaving a vanishing intercept $-2\gamma_{\text{eff}}=0$ rather than a nonzero signature.
\end{itemize}

\section{Exact-diagonalization models and benchmarks}
\label{sec:sm_ed}

In this section we specify the perturbed honeycomb $\Z_2$ toric-code and doubled-semion Hamiltonians, the simulated lattice and bipartition geometry, the exact $h_x=0$ isospectrality duality, and the finite-size scaling fits and $h_x\neq0$ checks supporting Fig.~\ref{fig:ed_benchmarks} of the main text.

\begin{figure}[t]
\centering
\includegraphics[width=\textwidth]{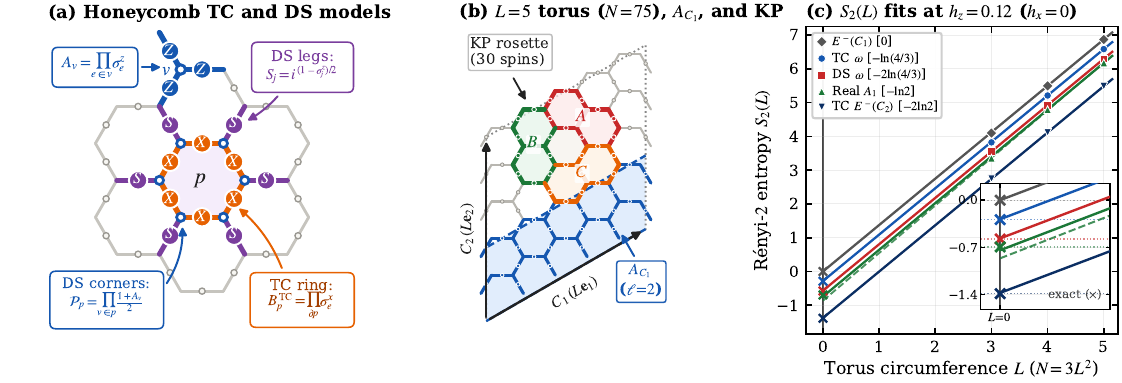}
\caption{Exact-diagonalization models, geometry, and finite-size scaling. (a)~Commuting honeycomb edge-lattice operators shared by $H_{\text{TC}}$ and $H_{\text{DS}}$: three-spin vertex star $A_v=\prod_{e\in v}\sigma_e^z$ (blue) and six-spin plaquette ring $B_p^{\text{TC}}=\prod_{e\in\d p}\sigma_e^x$ (orange), augmented in $B_p^{\text{DS}}$ by six exterior leg phases $S_j=i^{(1-\sigma_j^z)/2}$ (purple) and the six-vertex corner projector $\mathcal{P}_p=\prod_{v\in p}\tfrac{\I+A_v}{2}$ (blue rings). (b)~Simulated $L=5$ ($N=75$) $C_{3v}$ honeycomb torus spanned by $C_1(L\b e_1)$ and $C_2(L\b e_2)$, showing the $\ell=2$ cylinder strip $A_{C_1}$ (blue) and the contractible Kitaev--Preskill partition with three wedges $A,B,C$. (c)~R\'enyi-$2$ scaling $S_2(L)$ at $h_x=0$, $h_z=0.12$: solid lines show two-point ($L=4,5$) fits across $E^-(C_1)$, TC $C_3=\omega$, DS $C_3=\omega$, real $A_1$ (TC$=$DS), and TC $E^-(C_2)$; the dashed green line shows the three-point ($L=3,4,5$) $A_1$ fit; crosses on $L=0$ (enlarged in the inset) mark exact theoretical intercepts.}
\label{fig:sm_ed}
\end{figure}

\subheader{Perturbed honeycomb Hamiltonians and exact $h_x=0$ duality}
We place $N=3L^2$ spin-$\tfrac12$ degrees of freedom on the edges of an $L\times L$ periodic $C_{3v}$-symmetric honeycomb lattice (Fig.~\ref{fig:sm_ed}(a)--(b)), with $2L^2$ trivalent vertices $v$, $L^2$ hexagonal plaquettes $p$, and Pauli operators $\sigma_e^x,\sigma_e^z$ on each edge $e$ ($\sigma_e^z=+1$ empty, $\sigma_e^z=-1$ occupied string). Defining the vertex star $A_v\equiv\prod_{e\in v}\sigma_e^z$ and toric-code plaquette $B_p^{\text{TC}}\equiv\prod_{e\in\d p}\sigma_e^x$, the perturbed $\Z_2$ toric-code and six-vertex-projected Levin--Wen doubled-semion~\cite{Levin2005} Hamiltonians are
\begin{equation}
H_{\text{TC}}=-J_v\sum_v A_v-J_p\sum_p B_p^{\text{TC}}-h_x\sum_e\sigma_e^x-h_z\sum_e\sigma_e^z,
\qquad
H_{\text{DS}}=-J_v\sum_v A_v-J_p\sum_p B_p^{\text{DS}}-h_x\sum_e\sigma_e^x-h_z\sum_e\sigma_e^z,
\label{eq:sm_H_TC_DS}
\end{equation}
with $J_v=J_p=1$ and the doubled-semion plaquette operator
\begin{equation}
B_p^{\text{DS}}\equiv-\mathcal{P}_p\,B_p^{\text{TC}}\prod_{j\in\mathrm{legs}(p)}S_j,
\qquad
\mathcal{P}_p\equiv\prod_{v\in p}\frac{\I+A_v}{2},
\qquad
S_j\equiv i^{(1-\sigma_j^z)/2},
\label{eq:sm_Bp_DS}
\end{equation}
where $\mathrm{legs}(p)$ denotes the six outward edges radiating from plaquette $p$ (Fig.~\ref{fig:sm_ed}(a)). The ground-state manifold requires $\mathcal{P}_p=1$, so closed-loop parity forces an even number $N_{\text{legs}}\in\{0,2,4,6\}$ of occupied outward legs. The phase factor $-\prod_{j\in\mathrm{legs}(p)}S_j=-i^{N_{\text{legs}}}$ is real ($-1$ for $N_{\text{legs}}\in\{0,4\}$, $+1$ for $N_{\text{legs}}\in\{2,6\}$), making $B_p^{\text{DS}}$ real and Hermitian on the full $2^N$ space and ensuring $\prod_p B_p^{\text{DS}}=+\I$ on the closed-loop subspace for both odd and even $L$.

We now review a duality equivalence between the two models following Ref.~\cite{Levin2005}. At $h_x=0$, all $A_v$ commute with both Hamiltonians Eq.~\eqref{eq:sm_H_TC_DS}, restricting the low-energy manifold to the $2^{L^2+1}$-dimensional closed-loop subspace ($A_v=+1$ for all $v$). Each computational-basis state $\ket{\bs\sigma}$ in this subspace consists of $N_{\text{loops}}(\bs\sigma)$ disjoint closed occupied strings. Within the trivial-winding sector, the operator $B_p^{\text{TC}}$ changes $N_{\text{loops}}$ by an odd integer when $N_{\text{legs}}\in\{0,4\}$ (creating, destroying, merging, or splitting loops) and by an even integer when $N_{\text{legs}}\in\{2,6\}$ (deforming or reconnecting strands), so the diagonal unitary $U_{\text{DS}}\ket{\bs\sigma}\equiv(-1)^{N_{\text{loops}}(\bs\sigma)}\ket{\bs\sigma}$ maps $U_{\text{DS}} B_p^{\text{TC}} U_{\text{DS}}^\dagger=B_p^{\text{DS}}$ and yields
\begin{equation}
U_{\text{DS}}\,H_{\text{TC}}(h_x=0,h_z)\,U_{\text{DS}}^\dagger=H_{\text{DS}}(h_x=0,h_z).
\label{eq:sm_duality}
\end{equation}
Because $U_{\text{DS}}$ commutes with all translations, $C_{3v}$ operations, and contractible-loop partitions, the duality Eq.~\eqref{eq:sm_duality} means $H_{\text{TC}}$ and $H_{\text{DS}}$ share the exact same spectrum at $h_x=0$, with identical confinement transition $h_{z,c}\approx0.210$, identical Kitaev--Preskill TEE values $\gamma_{\text{KP}}$, and identical cylinder entropies for the lowest $A_1$ state (which lies in the trivial-winding sector at $h_z>0$). Since noncontractible winding parities distinguish $U_{\text{DS}}$, $C_3=\omega$ scaling and $(E,M_x=-1)$ subtraction separate the two models by a factor of two across the entire deconfined phase.

\subheader{Simulation setup, scaling fits, and $e\leftrightarrow m$ crossover}
We diagonalize the Hamiltonians Eq.~\eqref{eq:sm_H_TC_DS} ($J_v=J_p=1$) by symmetry-reduced Lanczos in the zero-momentum sectors $A_1$, $C_3=\omega$, and $(E,M_x=-1)$. At $h_x=0$ we work in the $2^{L^2+1}$-dimensional closed-loop subspace on $L=3,4,5$ ($N=27,48,75$), while at $h_x\neq0$ we diagonalize the full Hilbert space on $L=3$. Inside the closed-loop subspace, every loop configuration is specified by dual Ising spins $\tau_p=\pm1$ on the $L^2$ hexagons together with the two global winding parities around $C_1$ and $C_2$. For any bipartition $(A,\bar A)$, fixing the dual Ising spins on the boundary of $A$ decouples the interior spins of $A$ and $\bar A$ and block-diagonalizes $\rho_A$, making exact R\'enyi entropies tractable up to $N=75$.

Cylinder strips $A_{C_1}$ and $A_{C_2}=C_3^{-1}(A_{C_1})$ have width $\ell=\lfloor L/2\rfloor$. For the $L=5$ Kitaev--Preskill benchmark in Fig.~\ref{fig:ed_benchmarks}, we use a large contractible $C_3$-symmetric patch fitting on the $5\times5$ torus, which yields exact $\gamma_{\text{KP}}=\ln2$ at $h_x=h_z=0$ (any larger $C_3$-symmetric cluster wraps the torus). Because its $3$-hexagon diameter leaves only two hexagons of exterior separation across the periodic $L=5$ torus, $\gamma_{\text{KP}}$ stays accurate deep in the phase but degrades rapidly near confinement as correlations wrap around the torus.

Figure~\ref{fig:sm_ed}(c) illustrates the $S_2(L)$ circumference fits at $h_z=0.12$ ($h_x=0$). Because $L=4$ and $L=5$ share the same strip width $\ell=2$ whereas $L=3$ has $\ell=1$, Fig.~\ref{fig:ed_benchmarks}(a) uses two-point $(L=4,5)$ extrapolations. As the inset of Fig.~\ref{fig:sm_ed}(c) shows, the two-dimensional $A_1$ sector is more prone to finite-size effects, whereas the one-dimensional sectors $C_3=\omega$ and $(E,M_x=-1)$ track their exact intercepts closely.

\begin{figure}[t]
\centering
\includegraphics[width=\textwidth]{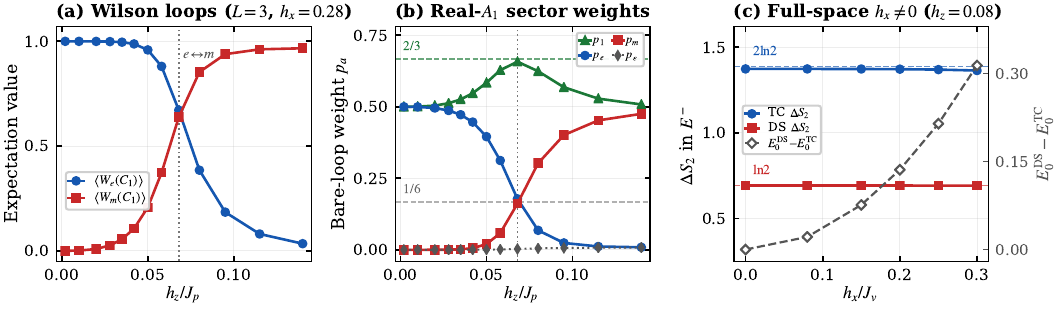}
\caption{Full-space ($L=3$, $N=27$, $2^{27}$ states) honeycomb ED checks supporting Fig.~\ref{fig:ed_benchmarks}. (a)~Wilson-loop expectations $\langle W_e(C_1)\rangle$ and $\langle W_m(C_1)\rangle$ in real $A_1$ at $h_x=0.28$, crossing at $h_z\approx0.068$ from $e$-dominated to $m$-dominated tunneling. (b)~Bare-Wilson-loop projector weights $p_a$ (defined in the text) serving as a finite-$L$ proxy for the real-$A_1$ MES weights $|c_a|^2$, rotating near $(2/3,1/6,1/6,0)$ at the crossover. (c)~Single-size cut difference $\Delta S_2$ in $(E,M_x=-1)$ at $h_z=0.08$ as $h_x\neq0$ lifts the $h_x=0$ duality Eq.~\eqref{eq:sm_duality} and splits the ground-state energies $E_0^{\text{DS}}-E_0^{\text{TC}}$ (right axis, dashed grey).}
\label{fig:sm_ed_crossover}
\end{figure}

Despite this, we show that the $A_1$ sector is stable against changes in ground-state character in Fig.~\ref{fig:sm_ed_crossover}(a)--(b), corresponding to the $e\leftrightarrow m$ crossover in Fig.~\ref{fig:ed_benchmarks}(c) of the main text. In the toric code Eq.~\eqref{eq:sm_H_TC_DS}, the transverse field $-h_x\sum_e\sigma_e^x$ generates electric-charge ($e$) tunneling along minimal honeycomb paths, whereas $-h_z\sum_e\sigma_e^z$ generates magnetic-flux ($m$) tunneling along dual paths. Fixing $h_x=0.28$ and sweeping $h_z$ therefore tunes the real-$A_1$ ground state smoothly from $e$-dominated ($\langle W_e(C_1)\rangle\approx1$) through a crossover at $h_z\approx0.068$ ($\langle W_e(C_1)\rangle\approx\langle W_m(C_1)\rangle$) to $m$-dominated ($\langle W_m(C_1)\rangle\approx1$). Because the dressed MES weights $|c_a|^2$ are not directly observable away from the fixed point, Fig.~\ref{fig:sm_ed_crossover}(b) plots the bare fixed-point Wilson-loop projector weights $p_a\equiv\tfrac14\langle(1\pm W_e(C_1))(1\pm W_m(C_1))\rangle$ [signs $(+,+)$, $(+,-)$, $(-,+)$, $(-,-)$ for $a=1,e,m,\e$]; on $L=3$, bare perimeter renormalization suppresses $\langle W_m(C_1)\rangle$ by at most $\sim3\%$, so $p_a$ tracks the real-$A_1$ trajectory through $(2/3,1/6,1/6,0)$ closely. From the real-$A_1$ constraint $c_1=c_e+c_m$, the exact $n=1$ and $n=3$ extrema are $\ln3-\tfrac73\ln2$ and $-\tfrac12\ln(44/9)$ (dashed lines in Fig.~\ref{fig:ed_benchmarks}(c)), realized right at the crossover while $n=2$ stays locked at $-\ln2$; in Fig.~\ref{fig:ed_benchmarks}(c), the non-universal area law at fixed $L=3$ is removed by subtracting the zero-intercept reference $S_n(A_{C_1};E^-)$. Finally, Fig.~\ref{fig:sm_ed_crossover}(c) confirms that once $h_x\neq0$ creates $A_v=-1$ defects and breaks the duality Eq.~\eqref{eq:sm_duality}, the single-size $(E,M_x=-1)$ cut difference $\Delta S_2$ stays locked near $2\ln2$ (TC) and $\ln2$ (DS).

\end{document}